\documentclass[5p,times]{elsarticle}
\usepackage{amsmath,amssymb,amsthm}
\usepackage{microtype}
\usepackage{enumitem}
\setlist[itemize]{label=$\bullet$}
\usepackage{xcolor}
\usepackage{tikz}
\usepackage[colorlinks=true,linkcolor=blue!50!black,citecolor=blue!50!black,urlcolor=blue!50!black]{hyperref}

\newtheorem{theorem}{Theorem}[section]
\newtheorem{lemma}[theorem]{Lemma}
\newtheorem{observation}[theorem]{Observation}

\theoremstyle{definition}
\newtheorem{definition}[theorem]{Definition}
\theoremstyle{remark}

\newcommand{\Area}{\mathrm{Area}}
\newcommand{\R}{\mathbb{R}}
\newcommand{\pr}{\prec'}
\newcommand{\inter}{\operatorname{int}}
\newcommand{\Pdown}{P_{\downarrow}}
\newcommand{\Pup}{P^{\uparrow}}
\newcommand{\Pb}{\overline{P}_{b}}
\newcommand{\Pt}{\overline{P}_{t}}
\newcommand{\MOP}{\textsf{MaxOrthoconvexPolygon}}
\journal{Information Processing Letters}

\begin{document}
\begin{frontmatter}
\title{Computing a Maximum-Area Empty Orthoconvex Polygon in Near-Quadratic Time}

\author[a]{Jos\'e Fern\'andez Goycoolea}
\ead{jose.fernandezg@umag.cl}
\author[b]{Luis H. Herrera}
\ead{luis.herrerab@utem.cl}
\author[c]{Pablo P\'erez-Lantero}
\ead{pablo.perez.l@usach.cl}
\author[d]{Carlos Seara\corref{cor1}}
\ead{carlos.seara@upc.edu}
\cortext[cor1]{Corresponding author.}

\address[a]{Departamento de Matem\'atica y F\'isica, Universidad de Magallanes, Punta Arenas, Chile}
\address[b]{Departamento de Inform\'atica y Computaci\'on, Universidad Tecnol\'ogica Metropolitana, Santiago, Chile}
\address[c]{Departamento de Matem\'atica y Ciencia de la Computaci\'on, Universidad de Santiago de Chile, Chile}
\address[d]{Departament de Matem\`atiques, Universitat Polit\`ecnica de Catalunya, Barcelona, Spain}

\begin{abstract}
Let $P$ be a set of $n$ points in general position in the interior of an axis-parallel rectangle $\mathcal{R}$. A polygon is orthoconvex if its edges are axis-parallel and its intersection with every horizontal or vertical line is empty or a line segment. In the \MOP{} problem, we look for an orthoconvex polygon of maximum area that is contained in $\mathcal{R}$ and whose interior contains no point of $P$. Nandy, Mukhopadhyaya and Bhattacharya solved this problem in $O(n^3)$ time and $O(n^2)$ space, and Gonz\'alez-Aguilar et al.\ gave a simpler algorithm with the same time and space bounds. We give an algorithm that reports an optimal polygon in $O(n^2\log n)$ time and $O(n^2)$ space. We use the same recurrences as Gonz\'alez-Aguilar et al., but we evaluate them in a more efficient way. The idea is simple: an ordered manipulation of staircases. For every entry of the dynamic programming table, the points on which the entry depends form a staircase, and the contribution of each of these points is a linear function. Hence, we find the point that gives the maximum with a query on the upper envelope of a set of lines, in $O(\log n)$ time.
\end{abstract}

\end{frontmatter}

\section{Introduction}

Let $\mathcal{R}$ be an axis-parallel rectangle in the plane, and let $P$ be a set of $n$ points in general position in the interior of $\mathcal{R}$, that is, no two points of $P$ have the same $x$-coordinate or the same $y$-coordinate. In this paper, a polygon is a closed simple polygonal region. A polygon is \emph{orthoconvex} if its edges are axis-parallel and its intersection with every horizontal or vertical line is empty or a line segment~\cite{RW88}. We say that a polygon is \emph{empty} if its interior contains no point of $P$. Points of $P$ may lie on the boundary of an empty polygon. We consider the following problem~\cite{GA21,NMB10}.
\begin{itemize}[leftmargin=*]
\item \MOP: Find an empty orthoconvex polygon of maximum area that is contained in $\mathcal{R}$.
\end{itemize}
Figure~\ref{fig:polygon}(a) shows an example. Orthoconvex polygons, and isothetic polygons in general, appear in VLSI layout design and in robot motion planning; see~\cite{NB03} and some references therein.

Problems on empty regions of maximum area among a set of points have a long history. For the largest empty axis-parallel rectangle, Naamad, Lee and Hsu~\cite{NLH84} gave an $O(n^2)$-time algorithm, Chazelle, Drysdale and Lee~\cite{CDL86} an $O(n\log^3 n)$-time algorithm, Aggarwal and Suri~\cite{AS87} an $O(n\log^2 n)$-time algorithm, and Chan~\cite{Cha21} an $O(n\,2^{O(\log^* n)}\log n)$-time algorithm. An empty \emph{staircase polygon} is an empty orthoconvex polygon that contains two opposite corners of $\mathcal{R}$. Nandy and Bhattacharya~\cite{NB03} found an empty staircase polygon of maximum area in $O(n^2)$ time and space. For \MOP, Nandy, Mukhopadhyaya and Bhattacharya~\cite{NMB10} gave an algorithm that takes $O(n^3)$ time and $O(n^2)$ space. Gonz\'alez-Aguilar et al.~\cite{GA21} gave a simpler algorithm with the same time and space bounds. Their algorithm uses the same three steps as their algorithms for maximum rectilinear convex subsets: it computes empty staircases, then empty orthoconvex polygons bounded by three staircases, and finally it combines two of these polygons along a \emph{2-separator}. Informally, a 2-separator is a rectangle contained in the polygon, with its top and bottom sides contained in the boundary of the polygon.

The following theorem summarizes our result. We use the real-RAM model of computation.

\begin{theorem}\label{thm:main}
Let $\mathcal{R}$ be an axis-parallel rectangle, and let $P$ be a set of $n$ points in general position in the interior of $\mathcal{R}$. Then \MOP{} can be solved in $O(n^2\log n)$ time and $O(n^2)$ space, and the algorithm reports an optimal polygon.
\end{theorem}

To our knowledge, Theorem~\ref{thm:main} gives the first subcubic algorithm for \MOP. The dynamic program of Gonz\'alez-Aguilar et al.\ has $O(n^2)$ entries, and each entry takes a maximum over $O(n)$ candidates~\cite{GA21}. Their problems on rectilinear convex hulls have the same structure, and we solved them in near-quadratic time~\cite{FHPS26b}, by combining a divide-and-conquer on the $x$-order of $P$ with the dynamic programming. In this paper, we do not need a divide-and-conquer, because of the following mechanism. For a fixed point $u$, the points of $P$ to the southeast of $u$ that span an empty rectangle with $u$ form an increasing staircase, and this staircase changes like a stack when $u$ moves to the left or up. The fact that the candidates of a transition are consecutive points in a list of points that span empty rectangles also appears in the algorithm of Gonz\'alez-Aguilar et al.\ for the empty staircase polygon~\cite[Lemma~6.1]{GA21}. In that problem, additional emptiness conditions bound the total number of candidates by $O(n^2)$, so the candidates can be enumerated. For orthoconvex polygons, these conditions do not exist, and we avoid the enumeration with stacks and upper envelopes.

The algorithm of Gonz\'alez-Aguilar et al.~\cite{GA21} has three steps. In the first step, it computes a table $D$ with the areas of some empty regions bounded by a staircase. In the second step, it computes a table $O$ with the areas of maximum empty orthoconvex polygons in a rectangle, by a recurrence with three terms. In the third step, it combines two entries of $O$ and an empty rectangle along a 2-separator. The third step takes $O(n^2)$ time. The first two steps take $O(n^3)$ time, because each of the $O(n^2)$ entries of $D$ and $O$ takes $O(n)$ time. We compute both tables in $O(n^2\log n)$ time, as follows.
\begin{itemize}[leftmargin=*]
\item We only use the columns of the tables that are needed for the optimum (Section~\ref{sec:GA}).
\item For an entry $O(p,q)$, let $u=(p_x,q_y)$. The candidates of the recursive terms of $O(p,q)$ are points of the staircase of $u$, with a new additional condition on their $y$-coordinate or on their $x$-coordinate (Observations~\ref{obs:chain} and~\ref{obs:cand}).
\item If we fix $q$ and move $u$ to the left, or if we fix $p$ and move $u$ up, then the staircase changes like a stack: a new point enters on one end, and it removes some points of the same end (Lemmas~\ref{lem:left} and~\ref{lem:up}).
\item For every recursive term, the candidates are either the run of points that leave the stack at the next update, or all the points of the stack. We scan the run directly. Each point leaves a stack at most once, so these scans take $O(n^2)$ time in the whole algorithm.
\item If all the points of the stack are candidates, then the term is the maximum of linear functions, one for each point of the stack, because the area of a rectangle is a product of coordinates. The slopes are sorted along the stack, so we keep these functions in a stack of lines, together with their upper envelope. When a point leaves the staircase, we remove its line, and the upper envelope goes back to its state before the insertion of this line (Lemma~\ref{lem:hull}).
\end{itemize}

In Section~\ref{sec:notation}, we give the notation. In Section~\ref{sec:GA}, we recall the algorithm of Gonz\'alez-Aguilar et al.~\cite{GA21}, written in coordinates and specialized to the columns that are needed for the optimum. In Section~\ref{sec:tools}, we prove the properties of the staircases and we describe the stack of lines with its upper envelope. In Section~\ref{sec:alg}, we compute the tables and prove Theorem~\ref{thm:main}. We give some concluding remarks in Section~\ref{sec:concl}.

\section{Notation and definitions}\label{sec:notation}

Without loss of generality, let $\mathcal{R}=[0,W]\times[0,H]$ with $W,H>0$. Given a point $p$ of the plane, let $p_x$ and $p_y$ be its $x$- and $y$-coordinates. For two points $p$ and $q$, we write $p\prec q$ if $p_x<q_x$ and $p_y<q_y$, and we write $p\pr q$ if $p_x<q_x$ and $p_y>q_y$. Every point $p$ defines four open quadrants: $Q_1(p)=\{t : p\prec t\}$, $Q_2(p)=\{t : t\pr p\}$, $Q_3(p)=\{t : t\prec p\}$ and $Q_4(p)=\{t : p\pr t\}$. For a point set $S$, let $M_4(S)$ be the union of the closures of the quadrants $Q_4(p)$, $p\in S$. Given two points $u$ and $v$ with $u_x\ne v_x$ and $u_y\ne v_y$, let $B(u,v)$ be the open axis-parallel rectangle with opposite corners $u$ and $v$, let $\overline{B}(u,v)$ be its closure, and let $P(u,v)=P\cap B(u,v)$. Given a set $X\subseteq\R^2$, let $\Phi(X)$ denote the condition $P\cap X=\emptyset$. For example, $\Phi(B(u,v))$ means that $P(u,v)=\emptyset$. We define $\max\emptyset=-\infty$.

We use the notation of Gonz\'alez-Aguilar et al.~\cite{GA21} for the corners and the sides of $\mathcal{R}$. Let $c_1=(W,H)$, $c_2=(0,H)$, $c_3=(0,0)$ and $c_4=(W,0)$ be the top-right, top-left, bottom-left and bottom-right corners of $\mathcal{R}$. For every point $t$ of the plane, let $x(t)=(t_x,0)$ and $y(t)=(W,t_y)$. Let $\Pb=\{x(p): p\in P\}$ and $\Pt=\{(p_x,H): p\in P\}$ be the projections of $P$ onto the bottom and top sides of $\mathcal{R}$. For a point $t\in\Pb\cup\Pt$, let $t'$ be the unique point of $P$ with $t'_x=t_x$. Let
\[
\Pdown=P\cup\Pb\cup\{c_4\} \qquad\text{and}\qquad \Pup=P\cup\Pt\cup\{c_2\}.
\]
The 2-separators use pairs $(p,q)$ with $p\in\Pdown$ and $q\in\Pup$. The tables use the \emph{rows} $p\in\Pdown$ and only the \emph{columns} $q\in P\cup\{c_2\}$. For a row $p$ and a column $q$, let $u(p,q)=(p_x,q_y)$.

To test emptiness, we use the grid induced by the axis-paralel lines through the elements of $P$~\cite{PS85}. For every $x$-coordinate $x$ and every $y$-coordinate $y$ of a point of $P\cup\{c_1,c_3\}$, let $F(x,y)$ be the number of points $t\in P$ with $t_x<x$ and $t_y<y$. We compute all these numbers in $O(n^2)$ time and space. For a grid coordinate $a$, let $a^+$ be the next grid coordinate after $a$ on the same axis. Then, for $a<b$ and $c<d$, the number of points of $P$ in the open rectangle $(a,b)\times(c,d)$ is
\[
F(b,d)-F(a^+,d)-F(b,c^+)+F(a^+,c^+).
\]
In particular, we can test $\Phi(B(p,q))$ for $p\in\Pdown$ and $q\in\Pup$ in $O(1)$ time, also when a point of $P$ lies on a side of $B(p,q)$.

\section{The algorithm of Gonz\'alez-Aguilar et al.}\label{sec:GA}

In this section, we recall the algorithm of Gonz\'alez-Aguilar et al.~\cite[Section~5]{GA21}. We write it in coordinates, because our algorithm needs to know exactly which points are candidates in each recurrence, and we specialize it to the columns $P\cup\{c_2\}$, which are the ones needed for the optimum. The entries of these columns only use entries of the same columns, so the recurrences and their correctness do not change~\cite{GA21}. We also use the existence of 2-separators~\cite[Lemma~5.5]{GA21}.

\begin{figure*}[t]
\centering
\begin{tikzpicture}[scale=0.5]
\draw (0,0) rectangle (12,8);
\fill[gray!22] (0,4)--(2,4)--(2,3)--(7,3)--(7,1)--(10.5,1)--(10.5,0)--(11.5,0)--(11.5,1.5)--(12,1.5)--(12,4.5)--(9.5,4.5)--(9.5,6)--(4,6)--(4,7)--(2.5,7)--(2.5,8)--(1,8)--(1,7.3)--(0,7.3)--cycle;
\draw[thick] (0,4)--(2,4)--(2,3)--(7,3)--(7,1)--(10.5,1)--(10.5,0)--(11.5,0)--(11.5,1.5)--(12,1.5)--(12,4.5)--(9.5,4.5)--(9.5,6)--(4,6)--(4,7)--(2.5,7)--(2.5,8)--(1,8)--(1,7.3)--(0,7.3)--cycle;
\foreach \p in {(2,4),(7,3),(10.5,1),(11.5,1.5),(9.5,4.5),(4,6),(2.5,7),(1,7.3),(3.2,1.6),(5.5,7.2),(8.8,7.1),(0.8,2.2),(8.6,0.5),(11,6.5)} \fill \p circle (3pt);
\node[below right] at (7,3) {$p$};
\node[above left] at (4,6) {$q$};
\node[left] at (0,8) {$c_2$}; \node[right] at (12,0) {$c_4$};
\node[right] at (12,8) {$c_1$}; \node[left] at (0,0) {$c_3$};
\node at (6,-1.4) {(a)};
\end{tikzpicture}\hspace{1cm}
\begin{tikzpicture}[scale=0.5]
\draw (0,0) rectangle (12,8);
\fill[gray!22] (0,4)--(2,4)--(2,3)--(4,3)--(4,7)--(2.5,7)--(2.5,8)--(1,8)--(1,7.3)--(0,7.3)--cycle;
\fill[gray!55] (4,3) rectangle (7,6);
\fill[gray!22] (7,3)--(7,1)--(10.5,1)--(10.5,0)--(11.5,0)--(11.5,1.5)--(12,1.5)--(12,4.5)--(9.5,4.5)--(9.5,6)--(7,6)--cycle;
\draw[thick] (0,4)--(2,4)--(2,3)--(7,3)--(7,1)--(10.5,1)--(10.5,0)--(11.5,0)--(11.5,1.5)--(12,1.5)--(12,4.5)--(9.5,4.5)--(9.5,6)--(4,6)--(4,7)--(2.5,7)--(2.5,8)--(1,8)--(1,7.3)--(0,7.3)--cycle;
\draw[dashed] (4,3)--(4,6); \draw[dashed] (7,3)--(7,6);
\foreach \p in {(2,4),(7,3),(10.5,1),(11.5,1.5),(9.5,4.5),(4,6),(2.5,7),(1,7.3)} \fill \p circle (3pt);
\node[below right] at (7,3) {$p$};
\node[above left] at (4,6) {$q$};
\node at (2,5.5) {$\mathcal{O}'$};
\node at (5.5,4.5) {$\overline{B}(p,q)$};
\node at (9.4,2.6) {$\mathcal{O}$};
\node at (6,-1.4) {(b)};
\end{tikzpicture}
\caption{(a)~An empty orthoconvex polygon contained in $\mathcal{R}$. Its boundary consists of four staircases and four segments on the sides of $\mathcal{R}$. The points of $P$ on the boundary are reflex vertices. (b)~A 2-separator $(p,q)$ of the polygon: the polygon is the union of a polygon $\mathcal{O}'$ feasible for the rotated pair, the closed rectangle $\overline{B}(p,q)$, and a polygon $\mathcal{O}$ feasible for $(p,q)$. The three pieces have pairwise disjoint interiors.}
\label{fig:polygon}
\end{figure*}
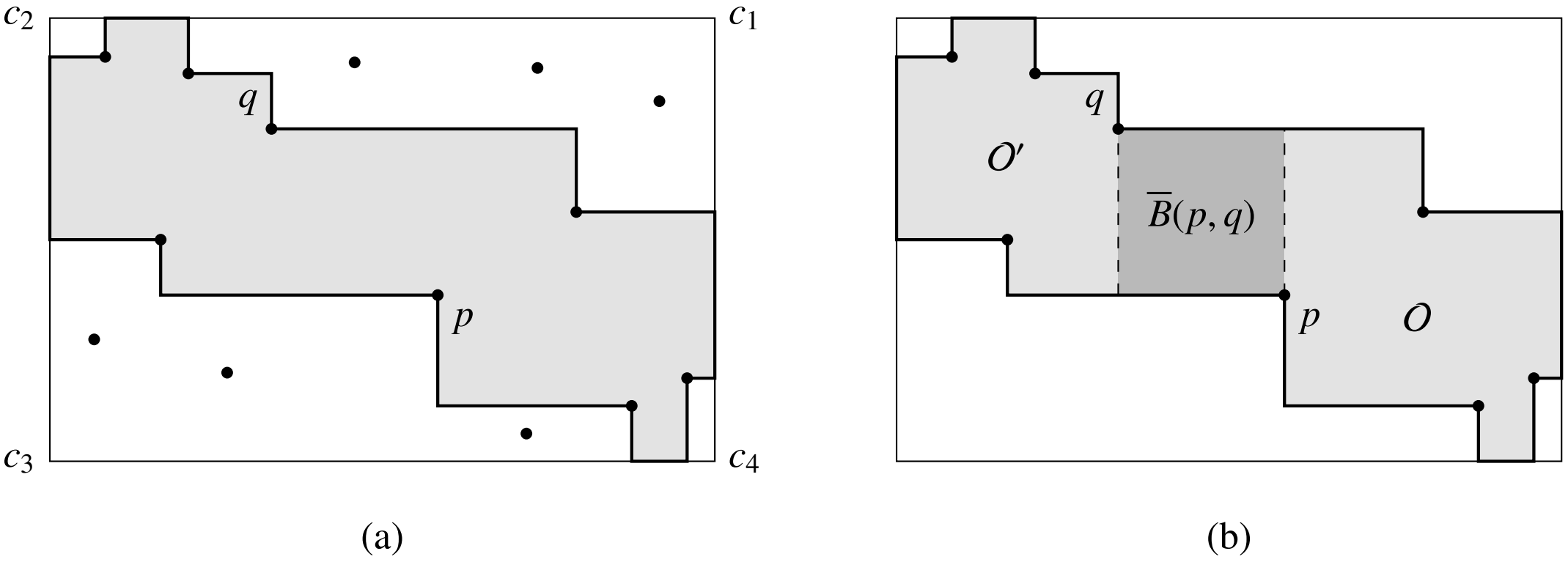

\subsection{Table entries}

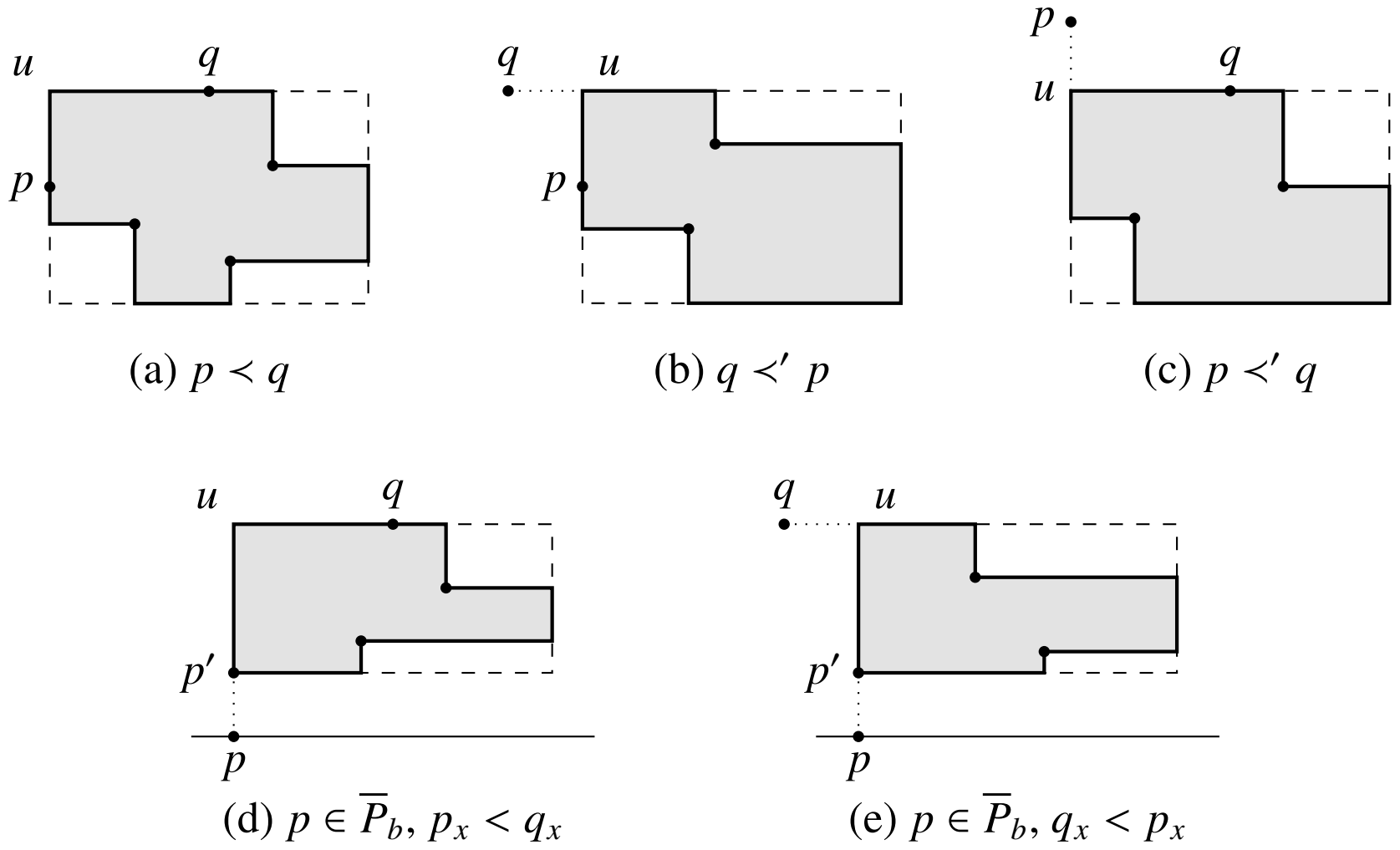
\begin{figure*}[t]
\centering
\begin{tikzpicture}[scale=0.42]
\draw[dashed] (0,0) rectangle (6,4);
\fill[gray!22] (0,4)--(4.2,4)--(4.2,2.6)--(6,2.6)--(6,0.8)--(3.4,0.8)--(3.4,0)--(1.6,0)--(1.6,1.5)--(0,1.5)--cycle;
\draw[thick] (0,4)--(4.2,4)--(4.2,2.6)--(6,2.6)--(6,0.8)--(3.4,0.8)--(3.4,0)--(1.6,0)--(1.6,1.5)--(0,1.5)--cycle;
\foreach \p in {(4.2,2.6),(3.4,0.8),(1.6,1.5)} \fill \p circle (3pt);
\fill (0,2.2) circle (3pt); \node[left] at (0,2.2) {$p$};
\fill (3,4) circle (3pt); \node[above] at (3,4) {$q$};
\node[above left] at (0,4) {$u$};
\node at (3,-1.3) {(a) $p\prec q$};
\end{tikzpicture}\hspace{0.8cm}
\begin{tikzpicture}[scale=0.42]
\draw[dashed] (0,0) rectangle (6,4);
\fill[gray!22] (0,4)--(2.5,4)--(2.5,3)--(6,3)--(6,0)--(2,0)--(2,1.4)--(0,1.4)--cycle;
\draw[thick] (0,4)--(2.5,4)--(2.5,3)--(6,3)--(6,0)--(2,0)--(2,1.4)--(0,1.4)--cycle;
\foreach \p in {(2.5,3),(2,1.4)} \fill \p circle (3pt);
\draw[dotted] (-1.4,4)--(0,4);
\fill (0,2.2) circle (3pt); \node[left] at (0,2.2) {$p$};
\fill (-1.4,4) circle (3pt); \node[above] at (-1.4,4) {$q$};
\node[above right] at (0,4) {$u$};
\node at (3,-1.3) {(b) $q\pr p$};
\end{tikzpicture}\hspace{0.8cm}
\begin{tikzpicture}[scale=0.42]
\draw[dashed] (0,0) rectangle (6,4);
\fill[gray!22] (0,4)--(4,4)--(4,2.2)--(6,2.2)--(6,0)--(1.2,0)--(1.2,1.6)--(0,1.6)--cycle;
\draw[thick] (0,4)--(4,4)--(4,2.2)--(6,2.2)--(6,0)--(1.2,0)--(1.2,1.6)--(0,1.6)--cycle;
\foreach \p in {(4,2.2),(1.2,1.6)} \fill \p circle (3pt);
\draw[dotted] (0,4)--(0,5.3);
\fill (0,5.3) circle (3pt); \node[left] at (0,5.3) {$p$};
\fill (3,4) circle (3pt); \node[above] at (3,4) {$q$};
\node[left] at (0,4) {$u$};
\node at (3,-1.3) {(c) $p\pr q$};
\end{tikzpicture}

\bigskip
\begin{tikzpicture}[scale=0.42]
\draw (-0.8,0)--(6.8,0);
\draw[dashed] (0,1.2) rectangle (6,4);
\fill[gray!22] (0,4)--(4,4)--(4,2.8)--(6,2.8)--(6,1.8)--(2.4,1.8)--(2.4,1.2)--(0,1.2)--cycle;
\draw[thick] (0,4)--(4,4)--(4,2.8)--(6,2.8)--(6,1.8)--(2.4,1.8)--(2.4,1.2)--(0,1.2)--cycle;
\foreach \p in {(4,2.8),(2.4,1.8)} \fill \p circle (3pt);
\draw[dotted] (0,0)--(0,1.2);
\fill (0,0) circle (3pt); \node[below] at (0,0) {$p$};
\fill (0,1.2) circle (3pt); \node[left] at (0,1.2) {$p'$};
\fill (3,4) circle (3pt); \node[above] at (3,4) {$q$};
\node[above left] at (0,4) {$u$};
\node at (3,-1.5) {(d) $p\in\Pb$, $p_x<q_x$};
\end{tikzpicture}\hspace{1.2cm}
\begin{tikzpicture}[scale=0.42]
\draw (-0.8,0)--(6.8,0);
\draw[dashed] (0,1.2) rectangle (6,4);
\fill[gray!22] (0,4)--(2.2,4)--(2.2,3)--(6,3)--(6,1.6)--(3.5,1.6)--(3.5,1.2)--(0,1.2)--cycle;
\draw[thick] (0,4)--(2.2,4)--(2.2,3)--(6,3)--(6,1.6)--(3.5,1.6)--(3.5,1.2)--(0,1.2)--cycle;
\foreach \p in {(2.2,3),(3.5,1.6)} \fill \p circle (3pt);
\draw[dotted] (0,0)--(0,1.2); \draw[dotted] (-1.4,4)--(0,4);
\fill (0,0) circle (3pt); \node[below] at (0,0) {$p$};
\fill (0,1.2) circle (3pt); \node[left] at (0,1.2) {$p'$};
\fill (-1.4,4) circle (3pt); \node[above] at (-1.4,4) {$q$};
\node[above right] at (0,4) {$u$};
\node at (3,-1.5) {(e) $p\in\Pb$, $q_x<p_x$};
\end{tikzpicture}
\caption{The five cases of an admissible pair $(p,q)$ with $p\ne c_4$. The dashed rectangle is $Z(p,q)$, whose top-left corner is $u=(p_x,q_y)$, and the shaded region is a feasible polygon. (a)~The required points are $u$, $p$ and $q$. (b)~The required points are $u$ and $p$. (c)~The required points are $u$ and $q$. (d)~The rectangle $Z(p,q)$ lies above the line $y=p'_y$, and the required points are $u$, $p'$ and $q$. (e)~The required points are $u$ and $p'$. In~(b) and~(e), the column $q$ may also be $c_2$.}
\label{fig:cases}
\end{figure*}

A pair $(p,q)$ with $p\in\Pdown$ and $q\in P\cup\{c_2\}$ is \emph{admissible} if one of the following conditions holds: (i)~$p\in P$, $q\ne p$ and $q\not\prec p$; (ii)~$p\in\Pb$ and $p'_y<q_y$; (iii)~$p=c_4$. Let $(p,q)$ be an admissible pair with $p\ne c_4$. Let $u=u(p,q)$, and let $y_0(p)=0$ if $p\in P$, and $y_0(p)=p'_y$ if $p\in\Pb$. Let
\[
Z(p,q)=[p_x,W]\times[y_0(p),q_y].
\]
A polygon is \emph{feasible} for $(p,q)$ if it is empty, orthoconvex, contained in $Z(p,q)$, and contains the following required points: the point $u$; the point $p$, if $p\in P$ and $p_y<q_y$; the point $p'$, if $p\in\Pb$; and the point $q$, if $q\in P$ and $p_x<q_x$. Figure~\ref{fig:cases} shows the five cases. If $p\in P$, then exactly one of the relations $p\prec q$, $q\pr p$ and $p\pr q$ holds, because $P$ is in general position and $c_2\pr p$. If $p\prec q$, then the required points are $u$, $p$ and $q$. If $q\pr p$, then they are $u$ and $p$, and this case includes $q=c_2$. If $p\pr q$, then they are $u$ and $q$. If $p\in\Pb$, then the required points are $u$, $p'$ and $q$ when $p_x<q_x$, and $u$ and $p'$ when $q_x<p_x$, which includes $q=c_2$. Then $O(p,q)$ is the maximum area of a feasible polygon for $(p,q)$, and we call a feasible polygon of this area a \emph{realizing polygon} $\mathcal{O}_{p,q}$. We set $O(c_4,q)=0$ for every column $q$.

\begin{figure*}[t]
\centering
\begin{tikzpicture}[scale=0.48]
\fill[gray!22] (0,0)--(1.8,0)--(1.8,2)--(3.8,2)--(3.8,3.2)--(6,3.2)--(6,4.4)--(8,4.4)--(8,6)--(0,6)--cycle;
\draw (0,0) rectangle (8,6);
\draw[thick] (1.8,0)--(1.8,2)--(3.8,2)--(3.8,3.2)--(6,3.2)--(6,4.4)--(8,4.4);
\foreach \p in {(1.8,2),(3.8,3.2),(6,4.4),(5,1.2)} \fill \p circle (3pt);
\fill (0,3.6) circle (3pt); \node[left] at (0,3.6) {$p$};
\fill (2.8,6) circle (3pt); \node[above] at (2.8,6) {$q$};
\node[above left] at (0,6) {$u$};
\node at (2.6,4.6) {$D(p,q)$};
\node at (4,-1.3) {(a) term~(A)};
\end{tikzpicture}\hfill
\begin{tikzpicture}[scale=0.48]
\draw (0,0) rectangle (8,6);
\fill[gray!55] (0,2.4) rectangle (2,6);
\fill[gray!22] (2,0.8)--(5,0.8)--(5,0)--(7,0)--(7,2.5)--(8,2.5)--(8,6)--(2,6)--cycle;
\draw[thick] (2,0.8)--(5,0.8)--(5,0)--(7,0)--(7,2.5)--(8,2.5);
\draw[dashed] (2,0)--(2,6);
\fill (0,3.6) circle (3pt); \node[left] at (0,3.6) {$p$};
\fill (2,2.4) circle (3pt); \node[below left] at (2,2.4) {$r$};
\foreach \p in {(5,0.8),(7,2.5)} \fill \p circle (3pt);
\fill (5.5,6) circle (3pt); \node[above] at (5.5,6) {$q$};
\node[above left] at (0,6) {$u$};
\node at (1,4.6) {\scriptsize $\overline{B}(u,r)$};
\node at (5,3.6) {$\mathcal{O}_{r,q}$};
\node at (4,-1.3) {(b) term~(B)};
\end{tikzpicture}\hfill
\begin{tikzpicture}[scale=0.48]
\draw (0,0) rectangle (8,6);
\fill[gray!55] (0,3.4) rectangle (4.4,6);
\fill[gray!22] (0,0.6)--(2.5,0.6)--(2.5,0)--(6.5,0)--(6.5,1.5)--(8,1.5)--(8,3.4)--(0,3.4)--cycle;
\draw[thick] (0,0.6)--(2.5,0.6)--(2.5,0)--(6.5,0)--(6.5,1.5)--(8,1.5);
\draw[dashed] (0,3.4)--(8,3.4);
\fill (0,1.6) circle (3pt); \node[left] at (0,1.6) {$p$};
\fill (4.4,3.4) circle (3pt); \node[below right] at (4.4,3.4) {$r$};
\foreach \p in {(2.5,0.6),(6.5,1.5)} \fill \p circle (3pt);
\fill (2.2,6) circle (3pt); \node[above] at (2.2,6) {$q$};
\node[above left] at (0,6) {$u$};
\node at (2.2,4.7) {\small $\overline{B}(u,r)$};
\node at (4.4,2) {$\mathcal{O}_{p,r}$};
\node at (4,-1.3) {(c) term~(C)};
\end{tikzpicture}
\caption{The terms of~\eqref{eq:O} in the case $p\prec q$. The rectangle is $Z(p,q)=[p_x,W]\times[0,q_y]$, whose top-left corner is $u=(p_x,q_y)$, and the required points are $u$, $p$ and $q$. (a)~Term~(A): $D(p,q)$ is the area of the shaded region, above the staircase defined by the points in the rectangle. (b)~Term~(B): the point $r$ is below $p$, the open rectangle $B(u,r)$ contains no point of $P$, and the polygon is the union of the closed rectangle $\overline{B}(u,r)$ (dark) and a realizing polygon $\mathcal{O}_{r,q}$ (light) to the right of $r$. (c)~Term~(C): the point $r$ is to the right of $q$, the open rectangle $B(u,r)$ contains no point of $P$, and the polygon is the union of $\overline{B}(u,r)$ (dark) and a realizing polygon $\mathcal{O}_{p,r}$ (light) below $r$.}
\label{fig:terms}
\end{figure*}
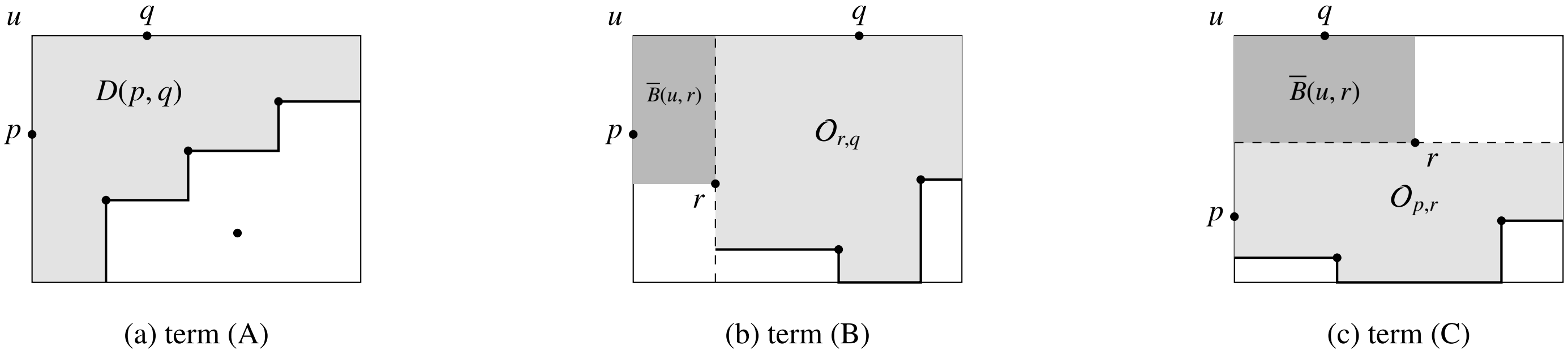

For $p\in P$, the rectangle $Z(p,q)$ is the closure of $B(x(p),y(q))$, and for $p\in\Pb$, it is the part of this closure above the line $y=p'_y$. The value $D(p,q)$ is the following area~\cite{GA21}. For an admissible pair $(p,q)$ with $p\ne c_4$,
\[
D(p,q)=\Area\Bigl(Z(p,q)\setminus M_4\bigl(P\cap\inter(Z(p,q))\bigr)\Bigr),
\]
where $\inter(X)$ is the interior of $X$. For $p\in\Pb$, Gonz\'alez-Aguilar et al.\ use the set $M_4(P(x(p),y(q))\cup\{p'\})$, which gives the same area, because $M_4(\{p'\})$ contains the part of $B(x(p),y(q))$ below the line $y=p'_y$. Hence $D(p,q)$ is the area of the part of $Z(p,q)$ above a staircase defined by the points of $P$ in it; see Figure~\ref{fig:terms}(a). The algorithm only needs $D(p,q)$ when $O(p,q)$ is defined.

\subsection{Recurrences}

Let $(p,q)$ be an admissible pair with $p\ne c_4$, and let $u=u(p,q)$. If $p\in P$, let
\begin{equation}\label{eq:O}
O(p,q)=\max\begin{cases}
D(p,q) & \text{(A)},\\
\Area(B(u,r))+O(r,q) \ \text{for } r\in N(p,q) & \text{(B)},\\
\Area(B(u,r))+O(p,r) \ \text{for } r\in N'(p,q) & \text{(C)},
\end{cases}
\end{equation}
where
\begin{align*}
N(p,q)&=\begin{cases}
\{r\in P\cap Q_4(p) : \Phi(B(u,r))\} & \text{if } p_y<q_y,\\
\{r\in P\cap Q_4(u) : \Phi(B(u,r))\} & \text{if } p_y>q_y,
\end{cases}\\
N'(p,q)&=\begin{cases}
\{r\in P\cap Q_4(q) : \Phi(B(u,r))\} & \text{if } p_x<q_x,\\
\{r\in P\cap Q_4(u) : \Phi(B(u,r))\} & \text{if } q_x<p_x.
\end{cases}
\end{align*}
If $p\in\Pb$, let
\begin{equation}\label{eq:Ob}
O(p,q)=\max\begin{cases}
D(p,q) & \text{(A)},\\
\Area(B(u,r))+O(p,r) \ \text{for } r\in N''(p,q) & \text{(C)},
\end{cases}
\end{equation}
where
\[
N''(p,q)=\begin{cases}
\{r\in P\cap Q_4(q)\cap Q_1(p') : \Phi(B(u,r))\} & \text{if } p_x<q_x,\\
\{r\in P\cap Q_4(u)\cap Q_1(p') : \Phi(B(u,r))\} & \text{if } q_x<p_x.
\end{cases}
\]
These are the recurrences (5.1) and (5.2) of Gonz\'alez-Aguilar et al.~\cite{GA21}, restricted to the columns $P\cup\{c_2\}$. There, the cases are written with the relations $p\prec q$, $q\pr p$ and $p\pr q$. For admissible pairs, the condition $p_y<q_y$ means $p\prec q$ or $q\pr p$, and the condition $p_x<q_x$ means $p\prec q$ or $p\pr q$. We call the three terms of Equation~\eqref{eq:O} and the two terms of Equation~\eqref{eq:Ob} terms~(A), (B) and~(C), and we call~(B) and~(C) the \emph{recursive} terms. All the pairs on the right-hand sides of Equation~\eqref{eq:O} and Equation~\eqref{eq:Ob} are admissible. Indeed, in term~(B) we have $r_y<q_y$, so $q\not\prec r$ and $q\ne r$, and in term~(C) we have $p_x<r_x$, so $r\not\prec p$, and if $p\in\Pb$, then $p'_y<r_y$.

The sets $N(p,q)$, $N'(p,q)$ and $N''(p,q)$ are sets of maximal points. Indeed, a point $r\in P\cap Q_4(u)$ satisfies $\Phi(B(u,r))$ if and only if no other point of $P\cap Q_4(u)$ is to the left of $r$ and above $r$. Hence $N(p,q)$ and $N'(p,q)$ are the maximal points of $P\cap Q_4(u)$ in a range of $y$-coordinates or of $x$-coordinates, and $N''(p,q)$ is the same for $P\cap Q_4(u)\cap Q_1(p')$. These maximal points form an increasing staircase, and we study these staircases in Section~\ref{sec:tools}.

\begin{lemma}[\cite{GA21}]\label{lem:rec}
For every admissible pair $(p,q)$ with $p\ne c_4$, the value $O(p,q)$ satisfies~\eqref{eq:O} if $p\in P$, and~\eqref{eq:Ob} if $p\in\Pb$.
\end{lemma}

The entries of the columns $P\cup\{c_2\}$ only use entries of the same columns, so Lemma~\ref{lem:rec} follows from the correctness of the recurrences (5.1) and (5.2)~\cite[Lemma~5.3]{GA21}.

We also use the table $O$ for a rotated point set. Let $\rho(x,y)=(W-x,H-y)$ be the rotation by $\pi$ around the center of $\mathcal{R}$. Note that $q\pr p$ if and only if $\rho(p)\pr\rho(q)$, that $\rho$ maps $\Pt$ to the projections of $\rho(P)$ onto the bottom side of $\mathcal{R}$, and that $\rho(c_2)=c_4$. For a point $t$ of the plane, let $\widehat{t}=c_2$ if $t$ lies on the top side of $\mathcal{R}$, and $\widehat{t}=t$ otherwise. Hence $\widehat{q}=c_2$ if $q\in\Pt$, and $\widehat{\rho(p)}=c_2$ if $p\in\Pb$ or $p=c_4$. For $p\in\Pdown$ and $q\in\Pup$ with $q\pr p$, let $O'(p,q)$ be the value $O(\rho(q),\widehat{\rho(p)})$ for the point set $\rho(P)$.

\subsection{2-separators}

Let $\mathcal{O}^*$ be an orthoconvex polygon that meets the top side and the bottom side of $\mathcal{R}$. Let $d$ be the leftmost point of $\mathcal{O}^*$ on the top side, and let $b$ be the rightmost point of $\mathcal{O}^*$ on the bottom side. We say that $\mathcal{O}^*$ is \emph{vertically separable} if $d_x<b_x$~\cite{GA21}. If $\mathcal{O}^*$ meets these two sides along segments of positive length, then $\mathcal{O}^*$ or its reflection $\sigma(\mathcal{O}^*)$ is vertically separable, where $\sigma(x,y)=(x,H-y)$~\cite[Lemma~2.11]{GA21}. A \emph{2-separator}~\cite[Definition~5.4]{GA21} of $\mathcal{O}^*$ is a pair $(p,q)$ with $p\in\Pdown$, $q\in\Pup$ and $q\pr p$, such that $\mathcal{O}^*$ is the union of three polygons with pairwise disjoint interiors: a polygon $\mathcal{O}'$ to the left of the line $x=q_x$ and above the line $y=p_y$, the closed rectangle $\overline{B}(p,q)$, and a polygon $\mathcal{O}$ to the right of the line $x=p_x$ and below the line $y=q_y$; see Figure~\ref{fig:polygon}(b). Moreover, $p$ is a vertex of the boundary chain of $\mathcal{O}^*$ that has $b$ as an endpoint and lies to the left of $b$, and $q$ is a vertex of the boundary chain that has $d$ as an endpoint and lies to the right of $d$~\cite{GA21}. A vertically separable orthoconvex polygon always has a 2-separator~\cite[Lemma~5.5]{GA21}.

We say that a pair $(p,q)$ with $p\in\Pdown$ and $q\in\Pup$ is a \emph{separator pair} if $q\pr p$, $\Phi(B(p,q))$ holds, and the following two conditions hold:
\[
p\in\Pb\ \Longrightarrow\ p'_y<q_y \qquad\text{and}\qquad q\in\Pt\ \Longrightarrow\ p_y<q'_y.
\]
The second condition is the first one in rotated coordinates, because $H-q'_y<H-p_y$. Equivalently, both $(p,\widehat{q})$ and $(\rho(q),\widehat{\rho(p)})$ are admissible pairs for the point sets $P$ and $\rho(P)$, respectively. Both conditions take $O(1)$ time to test.

\begin{theorem}\label{thm:sep}
The maximum area of an empty orthoconvex polygon contained in $\mathcal{R}$ is the maximum, over the point sets $P$ and $\sigma(P)$, of
\begin{equation}\label{eq:sep}
\begin{aligned}&\max\bigl\{\,O'(p,q)+\Area(B(p,q))+O(p,\widehat{q}) \;:\\ &\qquad\qquad (p,q) \text{ is a separator pair}\,\bigr\}.\end{aligned}
\end{equation}
\end{theorem}

\begin{proof}
The theorem follows from Lemma~5.5 and equation~(5.3) of Gonz\'alez-Aguilar et al.~\cite{GA21}, written with the columns $P\cup\{c_2\}$. We only justify the two differences. First, if $(p,q)$ is a separator pair with $q\in\Pt$, then $q_x<p_x$. Hence the entry $(p,q)$ of Gonz\'alez-Aguilar et al.\ has the same rectangle and the same required points as $(p,c_2)$, so we can use $O(p,\widehat{q})$. The same holds for $O'(p,q)$ after the rotation, because $\rho(p)_x<\rho(q)_x$. Second, let $(p,q)$ be a 2-separator of an empty orthoconvex polygon $\mathcal{O}^*$ of maximum area. If $p\in\Pb$, then the piece $\mathcal{O}$ lies above the line $y=p'_y$, and it meets $\overline{B}(p,q)$ along the segment $\{p_x\}\times[p'_y,q_y]$. Since $\mathcal{O}^*$ is a simple polygon, this segment has positive length, so $p'_y<q_y$. By rotation, if $q\in\Pt$, then $p_y<q'_y$. Conversely, these two conditions say that the entries $(p,\widehat{q})$ and $(\rho(q),\widehat{\rho(p)})$ are admissible, and that the three pieces meet along segments of positive length, so their union is an empty orthoconvex polygon~\cite{GA21}.
\end{proof}

Once the tables $O$ for $P$ and for $\rho(P)$ are computed, to compute the value in Equation~\eqref{eq:sep} takes $O(n^2)$ time. The tables $D$ and $O$ have $O(n^2)$ entries, and each entry takes $O(n)$ time if we evaluate the recurrences directly~\cite{GA21}. This is the only part of the algorithm that takes cubic time.

\section{Staircases, stacks and lines}\label{sec:tools}

In this section, we give the tools of our algorithm. The first one is a description of the candidates of Equation~\eqref{eq:O} and Equation~\eqref{eq:Ob}.

\begin{definition}\label{def:stair}
Let $u$ be a point and let $h$ be a number. The \emph{staircase} of $u$ above $h$ is the set
\[
\Sigma(u,h)=\{\,r\in P : u_x<r_x,\ h<r_y<u_y,\ \Phi(B(u,r))\,\}.
\]
We write $\Sigma(u)=\Sigma(u,0)$. Note that $\Sigma(u,h)=\emptyset$ if $u_y\le h$.
\end{definition}

\begin{observation}\label{obs:chain}
If $r,s\in\Sigma(u,h)$ and $r_x<s_x$, then $r\prec s$.
\end{observation}

\begin{proof}
If $r_y>s_y$, then $u_x<r_x<s_x$ and $s_y<r_y<u_y$, so $r\in B(u,s)$, a contradiction.
\end{proof}

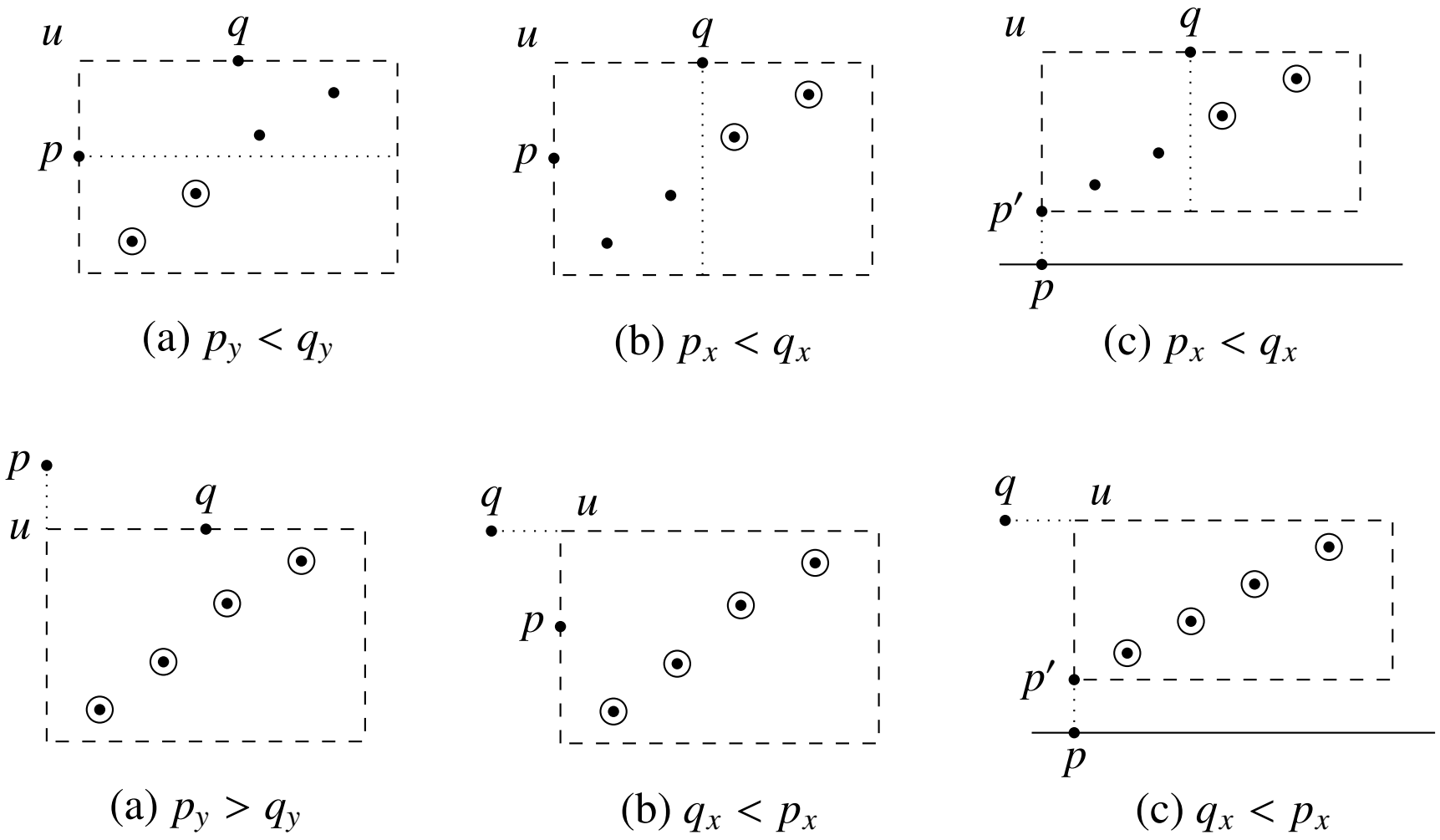
\begin{figure*}[t]
\centering
\begin{tikzpicture}[scale=0.42]
\draw[dashed] (0,0) rectangle (6,4);
\draw[dotted] (0,2.2)--(6,2.2);
\foreach \p in {(3.4,2.6),(4.8,3.4)} \fill \p circle (3pt);
\foreach \p in {(1,0.6),(2.2,1.5)} {\fill \p circle (3pt); \draw \p circle (7pt);}
\fill (0,2.2) circle (3pt); \node[left] at (0,2.2) {$p$};
\fill (3,4) circle (3pt); \node[above] at (3,4) {$q$};
\node[above left] at (0,4) {$u$};
\node at (3,-1.3) {(a) $p_y<q_y$};
\end{tikzpicture}\hspace{0.7cm}
\begin{tikzpicture}[scale=0.42]
\draw[dashed] (0,0) rectangle (6,4);
\draw[dotted] (2.8,0)--(2.8,4);
\foreach \p in {(1,0.6),(2.2,1.5)} \fill \p circle (3pt);
\foreach \p in {(3.4,2.6),(4.8,3.4)} {\fill \p circle (3pt); \draw \p circle (7pt);}
\fill (0,2.2) circle (3pt); \node[left] at (0,2.2) {$p$};
\fill (2.8,4) circle (3pt); \node[above] at (2.8,4) {$q$};
\node[above left] at (0,4) {$u$};
\node at (3,-1.3) {(b) $p_x<q_x$};
\end{tikzpicture}\hspace{0.7cm}
\begin{tikzpicture}[scale=0.42]
\draw (-0.8,0)--(6.8,0);
\draw[dashed] (0,1) rectangle (6,4);
\draw[dotted] (2.8,1)--(2.8,4); \draw[dotted] (0,0)--(0,1);
\foreach \p in {(1,1.5),(2.2,2.1)} \fill \p circle (3pt);
\foreach \p in {(3.4,2.8),(4.8,3.5)} {\fill \p circle (3pt); \draw \p circle (7pt);}
\fill (0,0) circle (3pt); \node[below] at (0,0) {$p$};
\fill (0,1) circle (3pt); \node[left] at (0,1) {$p'$};
\fill (2.8,4) circle (3pt); \node[above] at (2.8,4) {$q$};
\node[above left] at (0,4) {$u$};
\node at (3,-1.5) {(c) $p_x<q_x$};
\end{tikzpicture}

\bigskip
\begin{tikzpicture}[scale=0.42]
\draw[dashed] (0,0) rectangle (6,4);
\draw[dotted] (0,4)--(0,5.2);
\foreach \p in {(1,0.6),(2.2,1.5),(3.4,2.6),(4.8,3.4)} {\fill \p circle (3pt); \draw \p circle (7pt);}
\fill (0,5.2) circle (3pt); \node[left] at (0,5.2) {$p$};
\fill (3,4) circle (3pt); \node[above] at (3,4) {$q$};
\node[left] at (0,4) {$u$};
\node at (3,-1.3) {(a) $p_y>q_y$};
\end{tikzpicture}\hspace{0.7cm}
\begin{tikzpicture}[scale=0.42]
\draw[dashed] (0,0) rectangle (6,4);
\draw[dotted] (-1.3,4)--(0,4);
\foreach \p in {(1,0.6),(2.2,1.5),(3.4,2.6),(4.8,3.4)} {\fill \p circle (3pt); \draw \p circle (7pt);}
\fill (0,2.2) circle (3pt); \node[left] at (0,2.2) {$p$};
\fill (-1.3,4) circle (3pt); \node[above] at (-1.3,4) {$q$};
\node[above right] at (0,4) {$u$};
\node at (3,-1.3) {(b) $q_x<p_x$};
\end{tikzpicture}\hspace{0.7cm}
\begin{tikzpicture}[scale=0.42]
\draw (-0.8,0)--(6.8,0);
\draw[dashed] (0,1) rectangle (6,4);
\draw[dotted] (-1.3,4)--(0,4); \draw[dotted] (0,0)--(0,1);
\foreach \p in {(1,1.5),(2.2,2.1),(3.4,2.8),(4.8,3.5)} {\fill \p circle (3pt); \draw \p circle (7pt);}
\fill (0,0) circle (3pt); \node[below] at (0,0) {$p$};
\fill (0,1) circle (3pt); \node[left] at (0,1) {$p'$};
\fill (-1.3,4) circle (3pt); \node[above] at (-1.3,4) {$q$};
\node[above right] at (0,4) {$u$};
\node at (3,-1.5) {(c) $q_x<p_x$};
\end{tikzpicture}
\caption{The two cases of each item of Observation~\ref{obs:cand}. The point $u=(p_x,q_y)$ is the top-left corner of the dashed rectangle. The black points inside the rectangle form the staircase $\Sigma(u)$ in~(a) and~(b), and $\Sigma(u,p'_y)$ in~(c), and the circled points are the candidates. (a)~Term~(B) for $p\in P$: if $p_y<q_y$, then the candidates are the points below $p$; otherwise, all the points of the staircase are candidates. (b)~Term~(C) for $p\in P$: if $p_x<q_x$, then the candidates are the points to the right of $q$; otherwise, all the points of the staircase are candidates. (c)~Term~(C) for $p\in\Pb$: the same as in~(b), with the staircase above the line $y=p'_y$.}
\label{fig:cand}
\end{figure*}

Hence, if we sort $\Sigma(u,h)$ by $x$-coordinate, then the points are also sorted by $y$-coordinate. From now on, we consider $\Sigma(u,h)$ as a sequence sorted in this order, and a subset of $\Sigma(u,h)$ given by a condition as a subsequence. For a sequence $\Sigma$ of points and a point $t$, let $t+\Sigma$ and $\Sigma+t$ be the sequences obtained by inserting $t$ at the beginning and at the end of $\Sigma$, respectively. The next observation says that all the candidate sets of Section~\ref{sec:GA} are parts of a staircase. Figure~\ref{fig:cand} illustrates the two cases of each item.

\begin{observation}\label{obs:cand}
Let $(p,q)$ be an admissible pair with $p\ne c_4$, and let $u=u(p,q)$.
\begin{enumerate}[label=(\alph*)]
\item Let $p\in P$. If $p_y<q_y$, then $N(p,q)=\{r\in\Sigma(u): r_y<p_y\}$. If $p_y>q_y$, then $N(p,q)=\Sigma(u)$.
\item Let $p\in P$. If $p_x<q_x$, then $N'(p,q)=\{r\in\Sigma(u): r_x>q_x\}$. If $q_x<p_x$, then $N'(p,q)=\Sigma(u)$.
\item Let $p\in\Pb$. If $p_x<q_x$, then $N''(p,q)=\{r\in\Sigma(u,p'_y): r_x>q_x\}$. If $q_x<p_x$, then $N''(p,q)=\Sigma(u,p'_y)$.
\end{enumerate}
\end{observation}

\begin{figure*}[t]
\centering
\begin{tikzpicture}[scale=0.55]
\draw[dashed] (0,6)--(8.5,6); \node[right] at (8.5,6) {$y=q_y$};
\draw[dashed] (1.5,-0.3)--(1.5,6);
\draw[dotted] (1.5,2.0) rectangle (3.6,6);
\draw[gray] (2.4,-0.3)--(2.4,0.9)--(3.6,0.9)--(3.6,2.0)--(5,2.0)--(5,3.3)--(6.6,3.3)--(6.6,4.6)--(8.3,4.6);
\foreach \p in {(5,3.3),(6.6,4.6),(4.4,1.2)} \fill \p circle (3pt);
\foreach \p in {(2.4,0.9),(3.6,2.0)} {\fill \p circle (3pt); \draw \p circle (7pt);}
\fill (1.5,2.6) circle (3pt); \node[left] at (1.5,2.6) {$p$};
\fill (1.5,6) circle (2pt); \node[above] at (1.5,6) {$u$};
\node[right] at (5,3.3) {$r_3$}; \node[right] at (6.6,4.6) {$r_4$};
\node[below right] at (2.4,0.9) {$r_1$}; \node[right] at (3.7,2.2) {$r_2$};
\node[right] at (4.4,1.2) {$t$};
\node at (4.2,-1.4) {(a)};
\end{tikzpicture}\hspace{1.5cm}
\begin{tikzpicture}[scale=0.55]
\draw[dashed] (0,-0.3)--(0,6.2); \node[below] at (0,-0.3) {$x=p_x$};
\draw[dashed] (-0.3,4.8)--(7,4.8); \node[right] at (7,4.8) {$y=q_y$};
\draw[dotted] (0,2.8) rectangle (4.2,4.8);
\draw[gray] (1,-0.3)--(1,0.7)--(2.4,0.7)--(2.4,1.7)--(4.2,1.7)--(4.2,2.8)--(5.8,2.8)--(5.8,3.9)--(6.8,3.9);
\foreach \p in {(1,0.7),(2.4,1.7),(5,1.2)} \fill \p circle (3pt);
\foreach \p in {(4.2,2.8),(5.8,3.9)} {\fill \p circle (3pt); \draw \p circle (7pt);}
\fill (3.4,4.8) circle (3pt); \node[above] at (3.4,4.8) {$q$};
\fill (0,4.8) circle (2pt); \node[above left] at (0,4.8) {$u$};
\node[below right] at (1,0.7) {$r_1$}; \node[above left] at (2.4,1.7) {$r_2$};
\node[below right] at (4.3,2.7) {$r_3$}; \node[right] at (6,3.9) {$r_4$};
\node[right] at (5,1.2) {$t$};
\node at (3.5,-1.4) {(b)};
\end{tikzpicture}
\caption{The staircase $\Sigma(u)$, with $u=(p_x,q_y)$, is $\{r_1,r_2,r_3,r_4\}$, and the gray polyline is the boundary of the region above it. The point $t$ is not in $\Sigma(u)$, because $B(u,t)$ contains $r_2$. (a)~Column sweep: if we move the corner to the left of $p$, then $p$ enters the staircase and removes $r_1$ and $r_2$, which are the circled points with $y$-coordinate smaller than $p_y$. By Observation~\ref{obs:cand}(a), $N(p,q)=\{r_1,r_2\}$. The dotted rectangle is $B(u,r_2)$. (b)~Row sweep: if we move the corner above $q$, then $q$ enters the staircase and removes $r_3$ and $r_4$, which are the circled points with $x$-coordinate larger than $q_x$. By Observation~\ref{obs:cand}(b), $N'(p,q)=\{r_3,r_4\}$. The dotted rectangle is $B(u,r_3)$.}
\label{fig:stacks}
\end{figure*}
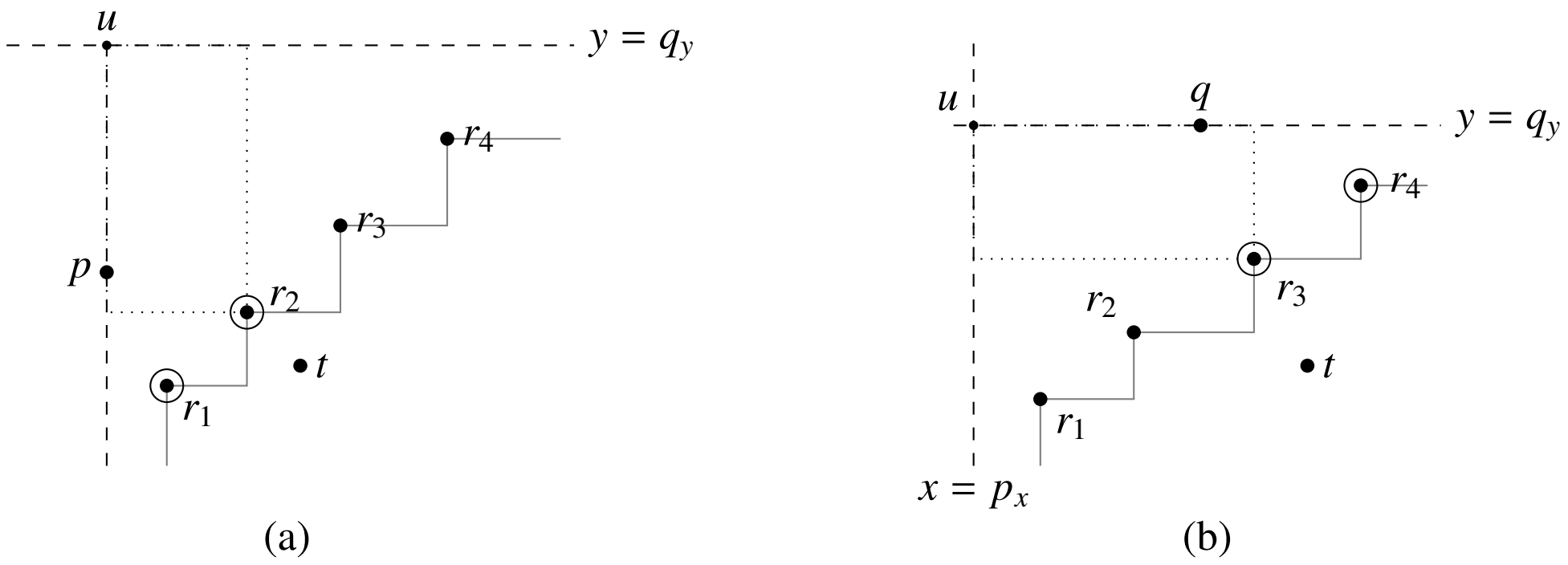

The next two lemmas show how a staircase changes when we move its corner to the left or up. Figure~\ref{fig:stacks} illustrates them.

\begin{lemma}\label{lem:left}
Let $u=(x,y)$ and $u^*=(x^*,y)$ with $x^*<x$, and let $h$ be a number. Assume that a point $t\in P$ is the only point of $P$ with $x$-coordinate in $(x^*,x]$. If $h<t_y<y$, then
\[
\Sigma(u^*,h)=t+\{r\in\Sigma(u,h): r_y>t_y\}.
\]
Otherwise, $\Sigma(u^*,h)=\Sigma(u,h)$.
\end{lemma}

\begin{lemma}\label{lem:up}
Let $u=(x,y)$ and $u^*=(x,y^*)$ with $y<y^*$, and let $h$ be a number. Assume that a point $t\in P$ is the only point of $P$ with $y$-coordinate in $[y,y^*)$. If $x<t_x$ and $h<t_y$, then
\[
\Sigma(u^*,h)=\{r\in\Sigma(u,h): r_x<t_x\}+t.
\]
Otherwise, $\Sigma(u^*,h)=\Sigma(u,h)$.
\end{lemma}

Lemmas~\ref{lem:left} and~\ref{lem:up} follow from the standard plane sweep algorithm that constructs the maximal points of a finite point set~\cite{KLP75,PS85}. Indeed, $\Sigma(u,h)$ is the set of maximal points of $P\cap Q_4(u)$ above the line $y=h$, that is, the points of this set such that no other point of this set is to the left and above, and moving the corner adds the point $t$ to this set.

By Observation~\ref{obs:chain} and Lemmas~\ref{lem:left} and~\ref{lem:up}, we keep every staircase in a stack. In a \emph{column sweep}, the corner moves to the left, the top of the stack is the leftmost point, and the points that leave the staircase are the points on the top of the stack with $y$-coordinate smaller than $t_y$. In a \emph{row sweep}, the corner moves up, the top of the stack is the rightmost point, and the points that leave the staircase are the points on the top of the stack with $x$-coordinate larger than $t_x$. If $t$ satisfies the condition of Lemma~\ref{lem:left} in a column sweep, or the condition of Lemma~\ref{lem:up} in a row sweep, then we push $t$ after the deletions. In a sweep, each point of $P$ enters the stack at most once and leaves it at most once.

The second tool, described in the following lemma, is a data structure that maintains a stack of lines that are always pushed in increasing (or decreasing) order of slopes, with maximum queries. Internally, it keeps in sorted order the lines that define the upper envelope of the lines of the stack. In the dual plane, this is equivalent to maintaining a stack of points that are always pushed in increasing (or decreasing) order of $x$-coordinate, and internally keeping the lower hull of the points. This is directly related to the data structures for dynamic convex hulls. See for example the stack convex hull data structure of Brewer, Brodal and Wang~\cite{BBW24}, and other similar data structures~\cite{FHS96,OvL81}. Despite this strong similarity, for simplicity and clarity, we give a direct description of our data structure using lines instead of points.

\begin{lemma}\label{lem:hull}
Let $m\ge1$. We can keep a stack of at most $m$ lines, whose slopes are strictly increasing from the bottom to the top, or strictly decreasing from the bottom to the top, with the following operations: push a line on the top, pop the line on the top, and, given $z\in\R$, report the maximum value at $z$ of the lines of the stack and a line that attains it. A pop takes $O(1)$ time, a push or a query takes $O(\log m)$ time, and the structure uses $O(m)$ space.
\end{lemma}

\begin{proof}
If the slopes are decreasing, then we replace every line $\ell(z)=\alpha z+\beta$ by the line $-\alpha z+\beta$, and every query value $z$ by $-z$. Hence we assume that the slopes are increasing. Let $\ell_1,\dots,\ell_k$ be the lines of the stack, from the bottom to the top, where $k\le m$, and let $G(z)=\max_i\ell_i(z)$ be the upper envelope of these lines. We say that a line of the stack is \emph{visible} (from above) if it is equal to $G$ on an interval of positive length. We keep the following data.
\begin{itemize}[leftmargin=*]
\item An array $L[1..m]$ and a number $s$, with $0\le s\le k$, such that $L[1],\dots,L[s]$ are the visible lines, sorted by slope. The entries $L[s+1],\dots,L[m]$ are not used by the queries, but they may contain lines that we need later.
\item A stack of triples, called the \emph{log}, with one triple for each line of the stack. The triple of a line records what its push changed, so that a pop can undo it.
\end{itemize}
For $2\le i\le s$, let $d_i$ be the $x$-coordinate of the intersection point between $L[i-1]$ and $L[i]$. Then $d_2<\dots<d_s$, and we can compute each $d_i$ in $O(1)$ time.

To push a line $\ell$, note that its slope is larger than the slopes of all the lines of the stack. Hence the visible lines after the push are $L[1],\dots,L[j]$ and $\ell$, for some $0\le j\le s$. For $i\ge2$, the line $L[i]$ remains visible if and only if $\ell(d_i)<G(d_i)$, and this condition holds for a prefix of the indices $i$. If $s\ge1$, then $L[1]$ remains visible. Hence we can find $j$ by binary search. We push the triple $(j,s,L[j+1])$ on the log, and then we set $L[j+1]\leftarrow\ell$ and $s\leftarrow j+1$. Note that $j+1\le k+1\le m$.

To pop the top line, we pop the top triple $(j,s_0,a)$ of the log, and we set $L[j+1]\leftarrow a$ and $s\leftarrow s_0$. This gives the array and the number $s$ as they were before the push of this line. Indeed, this push only changed $L[j+1]$ and $s$, and all the later pushes were already undone, in the reverse order.

To answer a query at $z$, note that $L[i-1](z)\le L[i](z)$ if and only if $d_i\le z$, for $2\le i\le s$. Hence the values $L[1](z),\dots,L[s](z)$ increase and then decrease, and the maximum is attained by $L[i]$, where $i$ is the largest index such that $i=1$ or $d_i\le z$. Since $d_2<\dots<d_s$, we can find $i$ by binary search. If $s=0$, then we report $-\infty$.

The array and the log have at most $m$ entries. A push and a query take $O(\log m)$ time, and a pop takes $O(1)$ time.
\end{proof}

\section{The algorithm}\label{sec:alg}

In this section, we compute the table $O$ in $O(n^2\log n)$ time and $O(n^2)$ space. We compute $D(p,q)$ when we need it, so we do not store table $D$.

\subsection{The order of computation and the invariant}\label{sec:order}

We visit the columns $q\in P$ in increasing order of $y$-coordinate, and then the column $c_2$. When we visit a column $q$, we compute $O(p,q)$ for every admissible pair: first for the rows $p\in P$, in decreasing order of $x$-coordinate, and then for the rows $p\in\Pb$, in any order. We skip a row $p\in P$ if $p=q$ or $q\prec p$, and a row $p\in\Pb$ if $p'_y\ge q_y$. We set $O(c_4,q)=0$. By Observation~\ref{obs:cand}, term~(B) of $O(p,q)$ only uses values $O(r,q)$ with $p_x<r_x$, which we computed before in the same column. Term~(C) uses only earlier columns. The rows of $\Pb$ have no term~(B), so their entries do not use other entries of the same column, and their order does not matter.

We use two kinds of stacks of points, which keep staircases as in Section~\ref{sec:tools}.
\begin{itemize}[leftmargin=*]
\item \emph{The column stack.} When we visit a column $q$, we start with an empty stack. While we visit the rows $p\in P$ in decreasing order of $x$-coordinate, this stack keeps the staircase $\Sigma((p_x,q_y))$. Its corner moves to the left, so we update the stack with a column sweep (Lemma~\ref{lem:left}). We use this stack for terms~(A) and~(B) of the rows of $P$, and we discard it when we finish the column.
\item \emph{The row stacks.} For every row $p\in P\cup\Pb$, we keep a stack during the whole algorithm. When we visit a column $q$, the stack of row $p$ keeps the staircase $\Sigma((p_x,q_y),y_0(p))$. Its corner moves up from one column to the next, so we update the stack with a row sweep (Lemma~\ref{lem:up}). We use the stack of row $p$ for term~(C) of $O(p,q)$, and also for term~(A) if $p\in\Pb$.
\end{itemize}
With each of these stacks of points, we keep a stack of lines of Lemma~\ref{lem:hull}, with one line for each point. We push (pop) the line of a point when we push (pop) the point. We call these structures of lines the \emph{column envelope} and the \emph{row envelopes}. We give the details of the updates, and we define the lines, in Sections~\ref{sec:col} and~\ref{sec:row}. The algorithm keeps the following invariant.

\medskip
\noindent\emph{Invariant.} Immediately before we compute an entry $O(p,q)$ of an admissible pair with $p\ne c_4$, the following holds.
\begin{enumerate}[label=(\roman*)]
\item If $p\in P$, then the column stack is $\Sigma((p_x,q_y))$, with its leftmost point on top, and the entry $O(r,q)$ is already computed for every point $r$ of this stack. If $p\in\Pb$, then we do not use the column stack.
\item The stack of row $p$ is $\Sigma((p_x,q_y),y_0(p))$, with its rightmost point on top, and the entry $O(p,r)$ is already computed for every point $r$ of this stack.
\end{enumerate}
\medskip

Table~\ref{tab:terms} shows how we compute the recursive terms. A scan inspects the points from the top of the stack and stops at the first point that does not satisfy the condition. We charge the successful inspections to the pops that follow, and the failed inspection to the entry.

\begin{table*}[t]
\centering
\renewcommand{\arraystretch}{1.25}
\begin{tabular}{|l|l|l|}
\hline
Term & Condition & How we take the maximum \\
\hline
(B), $p\in P$ & $p_y<q_y$ & Scan the points with $r_y<p_y$, which will be popped. \\
(B), $p\in P$ & $p_y>q_y$ & Query the column envelope at $p_x$. \\
(C), $q\in P$ & $p_x<q_x$ & Scan the points with $r_x>q_x$, which will be popped. \\
(C), either row & $q_x<p_x$ & Query the row envelope at $q_y$; this includes $q=c_2$. \\
\hline
\end{tabular}
\caption{How the recursive terms of an admissible entry $O(p,q)$ are computed.}
\label{tab:terms}
\end{table*}

\subsection{\texorpdfstring{The value of $D(p,q)$}{The value of D(p,q)}}\label{sec:D}

Let $(p,q)$ be an admissible pair with $p\ne c_4$, let $s_1,\dots,s_k$ be the points of $\Sigma((p_x,q_y),y_0(p))$ from left to right, where $s_{i,x}$ and $s_{i,y}$ denote the coordinates of $s_i$, and let $s_{k+1}=(W,q_y)$. Every point $r$ of $P\cap\inter(Z(p,q))$ that is not in the staircase satisfies $r\in Q_4(s)$ for some point $s$ of the staircase, so $Q_4(r)\subset Q_4(s)$. Hence $M_4(P\cap\inter(Z(p,q)))=M_4(\{s_1,\dots,s_k\})$. For $i=1,2,\dots,k$, the points of $[s_{i,x},s_{i+1,x}]\times[y_0(p),q_y]$ below the staircase, that is, in $M_4(\{s_1,\dots,s_k\})$, form a rectangle of area $(s_{i+1,x}-s_{i,x})(s_{i,y}-y_0(p))$. Thus
\begin{equation}\label{eq:D}
\begin{aligned}D(p,q)&=(W-p_x)(q_y-y_0(p))-E, \quad\text{where}\\ E&=\textstyle\sum_{i=1}^{k}(s_{i+1,x}-s_{i,x})(s_{i,y}-y_0(p)),\end{aligned}
\end{equation}
and $E=0$ if $k=0$. Note that $E$ depends only on $y_0(p)$ and on the points of the staircase.

We keep the value $E$ with the column stack and with every row stack, and we update it as follows.
\begin{itemize}[leftmargin=*]
\item Push of a point $t$ at the left end (column sweep): add $(x'-t_x)(t_y-y_0(p))$ to $E$, where $x'$ is the $x$-coordinate of the old leftmost point of the stack, or $W$ if the stack is empty. Indeed, $t$ adds the rectangle $[t_x,x']\times[y_0(p),t_y]$ below the staircase.
\item Push of a point $t$ at the right end (row sweep): add $(W-t_x)(t_y-y')$ to $E$, where $y'$ is the $y$-coordinate of the old rightmost point of the stack, or $y_0(p)$ if the stack is empty. Indeed, $t$ adds the rectangle $[t_x,W]\times[y',t_y]$ below the staircase.
\end{itemize}
We associate the old value of $E$ with each pushed point, and we restore it when we pop the point. Each update takes $O(1)$ time.

\subsection{Column sweep: terms (A) and (B) for the rows of P}\label{sec:col}

Fix a column $q$. We visit the rows $p\in P$ in decreasing order of $x$-coordinate, and we keep the staircase $\Sigma(u)$, where $u=(p_x,q_y)$, in a stack whose top is the leftmost point. Initially the stack is empty. After we compute $O(p,q)$ and before we go to the next row, we do the following, by Lemma~\ref{lem:left}. If $p_y<q_y$, then we pop the points $r$ with $r_y<p_y$, and we push $p$. Otherwise, the stack does not change. A skipped row satisfies $p_y\ge q_y$, so the stack does not change either.

\paragraph{Term~(A).} We use Section~\ref{sec:D}, with $y_0(p)=0$. That is, we compute $D(p,q)$ in constant time by using equation~\eqref{eq:D} and the value of $E$ of the current stack.

\paragraph{Term~(B).} Assume that $p_y<q_y$. By Observation~\ref{obs:cand}(a), $N(p,q)$ is the set of points $r$ of the stack with $r_y<p_y$, that is, the set of points that we pop after we compute $O(p,q)$. Hence we compute term~(B) by scanning these points before we pop them.

Assume that $p_y>q_y$. Since $q\not\prec p$, we have $p\pr q$. By Observation~\ref{obs:cand}(a), $N(p,q)=\Sigma(u)$, that is, all the points of the stack are candidates. For a point $r$ of the stack,
\[
\Area(B(u,r))+O(r,q)=(r_x-p_x)(q_y-r_y)+O(r,q)=\lambda_r(p_x),
\]
where $\lambda_r(z)=(r_y-q_y)\,z+r_x(q_y-r_y)+O(r,q)$ is a line. The slopes $r_y-q_y$ strictly decrease from the bottom to the top of the stack. Hence we keep the lines $\lambda_r$ of the points of the stack in the structure of Lemma~\ref{lem:hull}. When we push a point $r$, the value $O(r,q)$ is already computed, and we push the line $\lambda_r$ (recall that $q$ is fixed). Then term~(B) is the answer of the query at $z=p_x$.

\subsection{Row sweeps: terms (C), and term (A) for the bottom rows}\label{sec:row}

For every row $p\in P\cup\Pb$, we keep the staircase $\Sigma(u,y_0(p))$, where $u=(p_x,q_y)$ and $q$ is the current column, in a stack whose top is the rightmost point. Initially, all these stacks are empty. After we finish a column $q\in P$, we do the following for every row $p$, by Lemma~\ref{lem:up}. The point $q$ is eligible for the stack of row $p$ if $p_x<q_x$ and, when $p\in\Pb$, also $p'_y=y_0(p)<q_y$. If $q$ is eligible, then we pop the points $r$ with $q_x<r_x$, together with their lines, and we push $q$ and its line $\mu_q$ (defined below). Otherwise, the stack of row $p$ does not change. Note that every point $r$ in the stack of an ordinary row $p$ satisfies $p_x<r_x$, and every point $r$ in the stack of a bottom row $p$ satisfies also $p'_y<r_y$. Hence $(p,r)$ is admissible.

\paragraph{Term~(A) for the bottom rows.} We use Section~\ref{sec:D}, with $y_0(p)=p'_y$. That is, we compute $D(p,q)$ in constant time by using equation~\eqref{eq:D} and the value of $E$ of the stack of row $p$.

\paragraph{Term~(C), columns of $P$.} Let $q\in P$ be a column, and let $p$ be a row with $p\ne c_4$ such that $(p,q)$ is admissible. Assume first that $p_x<q_x$. By Observation~\ref{obs:cand}(b) and~(c), the candidates of term~(C) are the points $r$ of the stack of row $p$ with $q_x<r_x$. These points are on the top of the stack, and they are exactly the points that we pop after we finish column $q$, because $q$ is eligible for the stack of row $p$. Hence we compute term~(C) by scanning these points, and we pop them later.

Assume now that $q_x<p_x$. By Observation~\ref{obs:cand}(b) and~(c), all the points of the stack are candidates. For a point $r$ of the stack,
\[
\Area(B(u,r))+O(p,r)=(r_x-p_x)(q_y-r_y)+O(p,r)=\mu_r(q_y),
\]
where $\mu_r(z)=(r_x-p_x)\,z-(r_x-p_x)\,r_y+O(p,r)$ is a line. The slopes $r_x-p_x$ strictly increase from the bottom to the top of the stack. Hence, for every row, we keep the lines $\mu_r$ of the points of its stack in the structure of Lemma~\ref{lem:hull}. When we push a point $r$ on the stack of row $p$, the value $O(p,r)$ is already computed. Then term~(C) is the answer of the query at $z=q_y$.

\subsection{\texorpdfstring{The column $c_2$}{The column c2}}\label{sec:top}

After the last column of $P$, we process the single column $q=c_2=(0,H)$. For every row $p$, we have $q_x=0<p_x$, so all the points of the stack of row $p$ are candidates of term~(C). Hence, for term~(C) of every row, we query the row envelope at $z=q_y=H$. For term~(A) of the bottom rows, we use Section~\ref{sec:D}. For terms~(A) and~(B) of the rows of $P$, we use the column sweep of Section~\ref{sec:col}. Since every row $p\in P$ satisfies $p_y<H$, term~(B) only scans, and we do not need the column envelope for this column.

\begin{lemma}\label{lem:tables}
We can compute the table $O$ in $O(n^2\log n)$ time and $O(n^2)$ space.
\end{lemma}

\begin{proof}
The correctness follows from Lemma~\ref{lem:rec}, Observation~\ref{obs:cand}, Lemmas~\ref{lem:left} and~\ref{lem:up}, and the invariant. Across all columns, there are $O(n^2)$ pushes and pops of points, because each point enters the stack of a given column at most once. The same bound holds over all row stacks. The scans of the points that we pop and the updates of $E$ take $O(n^2)$ time in total. Each admissible entry makes at most one query to an envelope of lines. Indeed, an entry that needs both queries would have $p_y>q_y$ and $q_x<p_x$, hence $q\prec p$, which is not admissible. The bottom rows have no term~(B), and in column $c_2$, term~(B) needs no query. Each push of a line and each query takes $O(\log n)$ time, and each pop of a line takes $O(1)$ time. The update of all the row stacks after a column $q$ takes $O(n+k_q\log n)$ time, where $k_q$ is the number of pops, and $\sum_q k_q=O(n^2)$. Hence the total time is $O(n^2\log n)$. The table, the grid, the $O(n)$ row structures of size $O(n)$ each, and one column structure, which we reuse, use $O(n^2)$ space.
\end{proof}

\subsection{Proof of Theorem~\ref{thm:main}}

We compute the grid of Section~\ref{sec:notation} for $P$ and for $\sigma(P)$. For each of the point sets $P$, $\rho(P)$, $\sigma(P)$ and $\rho(\sigma(P))$, we compute the table $O$ with Lemma~\ref{lem:tables}. Then we evaluate~\eqref{eq:sep} over the separator pairs of $P$ and of $\sigma(P)$ in $O(n^2)$ time, and Theorem~\ref{thm:sep} gives the optimal area. The total time is $O(n^2\log n)$ and the total space is $O(n^2)$.

To report an optimal polygon, we save the winning orientation and the separator pair $(p,q)$. For every entry $O(p,q)$, we store the term that attains the maximum and, for terms~(B) and~(C), the point $r$ that attains it. In a scan, we know $r$. In a query to an envelope, the line that attains the maximum gives $r$. A step of type~(B) strictly increases the $x$-coordinate of the row, and a step of type~(C) strictly decreases the $y$-coordinate of the column. Hence each piece is recovered in $O(n)$ steps. At the final step of type~(A), we recover the staircase of the clipped rectangle $Z(p,q)$ by scanning the points of $P$ in increasing order of $x$-coordinate and keeping the points in $\inter(Z(p,q))$ whose $y$-coordinate is larger than the $y$-coordinates of all the previous points in $\inter(Z(p,q))$. Indeed, these are exactly the points $r$ with $\Phi(B(u,r))$. We append the pieces of the boundary in order, we merge collinear edges, and we undo the rotation and the reflection. This takes $O(n)$ time and does not store a staircase for every entry. This proves Theorem~\ref{thm:main}. \qed

\section{Concluding remarks}\label{sec:concl}

We solved \MOP{} in $O(n^2\log n)$ time and $O(n^2)$ space. Only the operations on the upper envelopes add a logarithmic factor to the quadratic bound. In every sweep, the queries are monotone: in a column, $p_x$ decreases, and in a row, $q_y$ increases. However, the stacks change between two queries, so we do not know how to answer them in $O(1)$ amortized time. The empty staircase problem already admits a quadratic-time algorithm~\cite{GA21,NB03}. In the dynamic program of Gonz\'alez-Aguilar et al.~\cite{GA21}, the total number of candidates over all the entries is quadratic. A subquadratic algorithm would have to avoid evaluating all the entries explicitly in the worst case.

\medskip
\small

\noindent{\bf Acknowledgements:} Luis H. Herrera is partially supported by the Initiation in Research Projects Competition, year 2026, code PII26-02, Universidad Tecnol\'ogica Metropolitana, Chile. Pablo P\'erez-Lantero is partially supported by project DICYT 042632PL\_REG, Vicerrector\'ia de Investigaci\'on, Desarrollo e Innovaci\'on USACH (Chile). Carlos Seara is partially supported by project PID2023-150725NB-I00, funded by MICIU/AEI/10.13039/501100011033 of the Spanish Ministry of Science and Innovation, and by SGR 2023 (2021SGR00266) of Generalitat de Catalunya.

\medskip

\noindent{\bf AI use statement:} The results were developed through interactions between the authors and Gilberto (a.k.a. ChatGPT) and Claudia (a.k.a. Claude). The paper was written by the authors with assistance from these LLMs.

\end{document}